\documentclass{article}

\usepackage{microtype}
\usepackage{graphicx}
\usepackage{subcaption}
\usepackage{booktabs}

\usepackage{hyperref}

\usepackage[preprint]{icml2026}

\usepackage{amsmath}
\usepackage{amssymb}
\usepackage{mathtools}
\usepackage{enumitem}
\usepackage{xspace}
\usepackage{tikz}
\usetikzlibrary{positioning, arrows.meta, fit, backgrounds, shapes.geometric, calc}

\usepackage[capitalize,noabbrev]{cleveref}

\newcommand{\TERIM}{\textsc{TERIM}\xspace}
\newcommand{\FocusFire}{\textsc{Focus Fire}\xspace}
\newcommand{\Kite}{\textsc{Kite}\xspace}
\newcommand{\Chase}{\textsc{Chase}\xspace}
\newcommand{\Guard}{\textsc{Guard}\xspace}

\icmltitlerunning{Curriculum-Induced Compositional Specialists for Cooperative MARL}

\begin{document}

\twocolumn[
\icmltitle{TERIM: Curriculum-Induced Compositional Specialists \\
           for Auditable Cooperative Multi-Agent Reinforcement Learning}

\icmlsetsymbol{equal}{*}

\begin{icmlauthorlist}
\icmlauthor{Kanat Ozgen}{tufts}
\end{icmlauthorlist}

\icmlaffiliation{tufts}{Department of Computer Science, Tufts University, Medford, MA, USA}

\icmlcorrespondingauthor{Kanat Ozgen}{kanat.ozgen@tufts.edu}

\icmlkeywords{Compositional Learning, Multi-Agent Reinforcement Learning, Modular Architectures, Interpretability, Curriculum Learning}

\vskip 0.3in
]

\printAffiliationsAndNotice{}

\begin{abstract}
We study whether cooperative multi-agent reinforcement learning (MARL)
policies can be decomposed into named, reusable compositional
primitives, and whether such a decomposition can be made interpretable
at deployment. We introduce \TERIM, a multi-head cooperative MARL
architecture in which $K=4$ specialist policy decoders are bootstrapped
through a reward-shaped curriculum and then dynamically composed by a
hierarchical selector, with the active head recorded at each timestep. Each specialist is named by
construction, the composition trace is discrete and human-readable, and
the trained policy is structurally amenable to inspection by a
general-purpose language model. On SMACv2 Protoss 5v5, the full model had a higher mean win rate than the no-curriculum and shared-decoder variants in a 12-condition ablation suite, with substantial variation across seeds. A
MAPPO baseline trained with the same interaction budget reaches $0.463\pm0.057$
versus $0.433\pm0.074$ for \TERIM{}, under the same interaction budget. The three-seed comparison does
not establish performance equivalence or a reliable difference. Forced-head behavioral diagnostics
indicate that the learned specialists retain spatial and targeting
signatures partially aligned with their intended behaviors. An LLM-mediated case study illustrates how the recorded routing decisions can be inspected alongside actions and positions in ten episodes from one checkpoint.
Code and seed-level results for the ablation study are available at \url{https://github.com/koezgen/terim}.
\end{abstract}

\section{Introduction}
\label{sec:intro}

Cooperative multi-agent reinforcement learning has demonstrated strong
performance on competitive benchmarks, but in many settings of
practical interest aggregate win rate is not the only quantity that
matters. In multi-robot coordination, human-AI teaming, and scenarios
where operators inspect system behavior after deployment, it can be
useful to know which named behavioral primitive each agent is
currently executing, how that primitive was selected, and whether the
team-level composition is consistent with the tactical situation.
This is a question about \emph{compositional structure}: the team
policy is treated not as a monolithic mapping from observations to
actions but as a dynamic composition of reusable named components.

The dominant paradigm in cooperative MARL, parameter sharing with a
single shared policy, provides limited direct structure for this kind
of compositional inspection. When all agents execute the same network
with different inputs, there is no inspectable variable that
distinguishes one agent's behavior from another. Latent role methods
such as ROMA \citep{wang2020roma} and RODE \citep{wang2021rode}
introduce role embeddings or action subsets, but the resulting
``components'' are discovered from data without committing to a fixed
semantic vocabulary. An operator cannot ask ``which named strategy is
agent~3 currently executing?'' and receive a meaningful answer.

We argue that for many applications, the named primitives \emph{should}
be specified ex ante. A UAV swarm might require reconnaissance,
suppression, escort, and relay modes; a robot team might require
loading, transport, unloading, and inspection roles. The compositional
question is then how to install a named vocabulary into a multi-head
policy reliably, how to dynamically compose those primitives at
runtime, and how to make the composition itself inspectable.

\begin{figure}[t]
\centering
\includegraphics[width=\columnwidth]{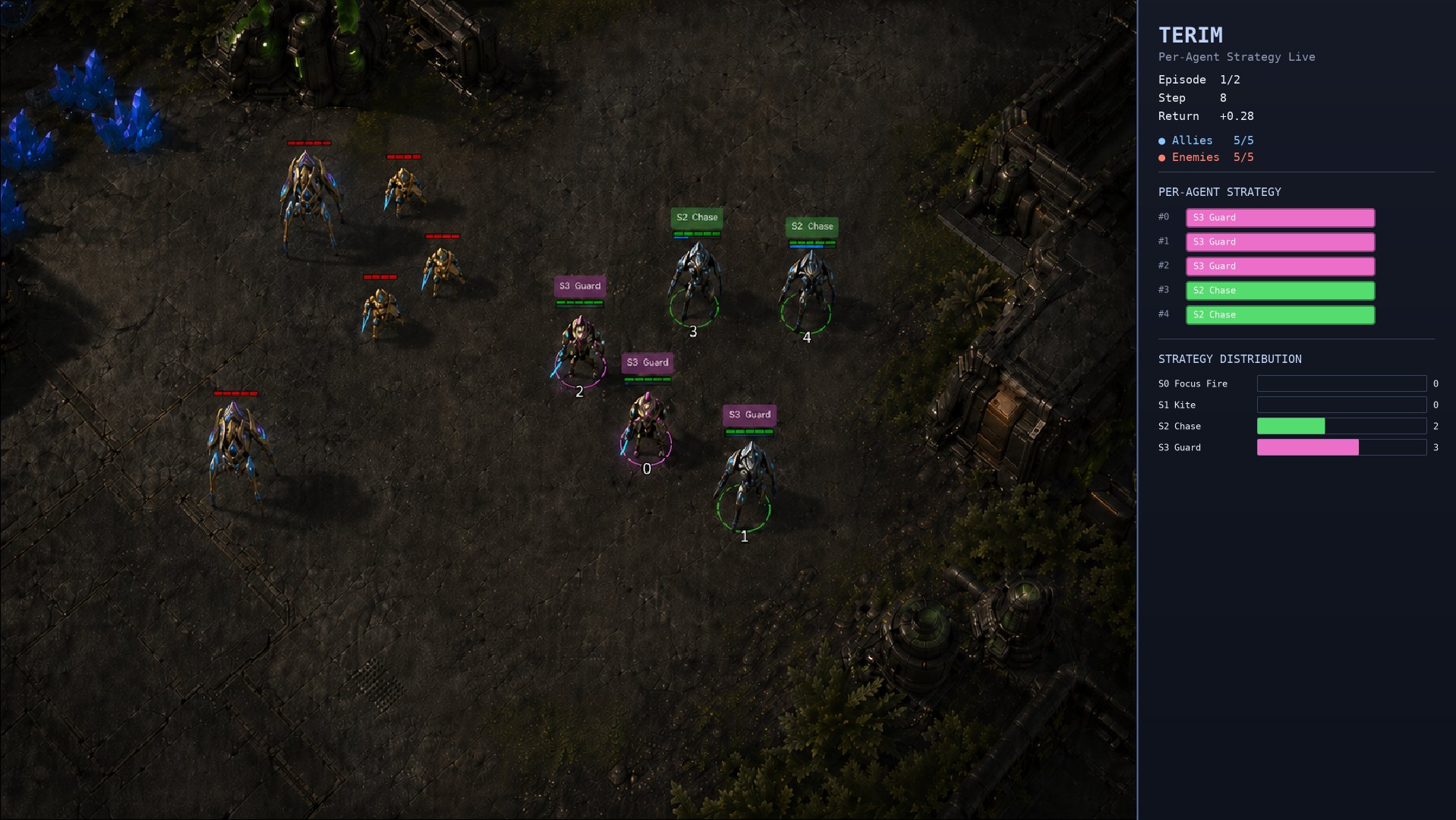}
\caption{The \TERIM{} per-step composition trace rendered live during
a SMACv2 Protoss 5v5 episode. Each agent token is annotated with the
named compositional primitive currently active for that agent (here,
three agents executing \Guard{} and two executing \Chase{}); the
right sidebar reports the team-level distribution at the same
timestep. The trace is discrete and human-readable by construction,
which is the property exercised by the LLM-mediated audit in
\cref{sec:llm-audit}.}
\label{fig:audit_screenshot}
\end{figure}

We present \TERIM{} as an empirical vehicle for these questions.
\TERIM{} maintains $K$ specialist policy decoders, each bootstrapped
through a dedicated reward-shaped curriculum stage that installs a
distinct behavioral prior. After this compositional warmup, all heads
compete in joint training, where a two-stage hierarchical selector
proposes a team-level primitive and individual agents may deviate to
adapt to local circumstances. The active primitive for each agent at
each timestep is logged as a discrete tuple, producing a structured
trace of the team's compositional behavior
(\cref{fig:audit_screenshot}).

\paragraph{Contributions.} The contribution of this paper is empirical
rather than algorithmic. We do not claim that \TERIM{} sets a new
state of the art; in our interaction-matched comparison, it has a final mean win rate of 0.433 versus 0.463 for MAPPO.
We use \TERIM{} as a testbed to study:
\begin{enumerate}[leftmargin=1.5em,topsep=2pt,itemsep=1pt]
  \item \textbf{Compositional architecture and curriculum.} A
    multi-head MARL architecture with reward-shaped curriculum is
    proposed and a 12-condition multi-seed ablation suite examines
    associations between compositional design choices and observed outcomes.
  \item \textbf{Behavioral diagnostics.} A simple forced-head protocol
    tests whether the learned specialists retain spatial and targeting
    signatures consistent with their reward shapings, with partial alignment across the measured proxies after joint training.
  \item \textbf{Auditable composition.} The discrete composition
    trace is documented, situated as a structural-accountability
    signal, and shown to be amenable to qualitative inspection by a
    general-purpose language model. The case study illustrates how an analyst can use the trace to identify individual routing decisions for further investigation.
\end{enumerate}

\section{Related Work}
\label{sec:related}

\paragraph{Compositionality in cooperative MARL.}
The centralized-training, decentralized-execution (CTDE) paradigm
underlies most modern cooperative MARL, with value-decomposition
methods such as VDN \citep{sunehag2018vdn}, QMIX \citep{rashid2018qmix},
QTRAN \citep{son2019qtran}, and on-policy actor-critic variants
including COMA \citep{foerster2018coma}, MADDPG \citep{lowe2017maddpg},
and MAPPO \citep{yu2022mappo}. Within this literature, a line of work
attempts to recover compositional behavioral structure on top of a
shared backbone: ROMA \citep{wang2020roma} learns continuous role
embeddings via specialization and identifiability regularizers, RODE
\citep{wang2021rode} grounds roles in action-effect clustering, and
LDSA \citep{yang2022ldsa} and ALMA \citep{iqbal2022alma} push further
on dynamic skill assignment and factored task decompositions. These
methods produce decompositions that are \emph{discovered} but
\emph{latent}: there is no fixed semantic vocabulary the operator can
query at runtime. Other compositional tools include zero-shot
coordination \citep{hu2020otherplay}, ad-hoc teamwork
\citep{stone2010adhoc}, and human-AI coordination
\citep{carroll2019overcooked}, all of which highlight that
unconstrained shared policies do not naturally produce reusable
compositional behavior.

\paragraph{Modular and dynamic architectures.}
The architectural backbone of \TERIM{}, a discrete gating mechanism
selecting among $K$ independent expert modules, has antecedents in
hierarchical RL (the options framework
\citep{sutton1999options,bacon2017optioncritic}, FeUdal Networks
\citep{vezhnevets2017feudal}, HiRO \citep{nachum2018hiro}) and in the
mixture-of-experts (MoE) literature
\citep{jacobs1991moe,shazeer2017moe,fedus2022switch}. Hierarchical RL
typically discovers options from environment reward, with the option
``names'' remaining arbitrary indices. MoE gating optimizes
performance and capacity utilization but identifies router collapse
as a central failure mode, addressed via auxiliary load-balancing
losses. Modular neural architectures
\citep{andreas2016modular,lake2017buildinglikepeople} are
compositional by design but are typically applied outside RL.
\TERIM{} differs from each: the compositional vocabulary is fixed by
domain semantics rather than discovered, the routing decision is
designed to be inspectable rather than purely performance-optimal,
and curriculum-separated warmup (absent from standard MoE training)
is the mechanism intended to ground the named primitives before
competition opens.

\paragraph{Interpretability and accountability of composed policies.}
Doshi-Velez and Kim \citep{doshi2017rigorous} distinguish intrinsic
interpretability from post-hoc explanation. Saliency maps for Atari
agents \citep{greydanus2018saliency}, reward decomposition
\citep{juozapaitis2019reward}, programmatic
\citep{verma2018programmatic} and decision-tree
\citep{bastani2018verifiable} extractions all sit on this spectrum.
Heuillet et al. \citep{heuillet2022explainable} survey the field and
note that multi-agent explainability is comparatively underexplored.
In parallel, language models are increasingly used as post-hoc
analysts of agent behavior
\citep{wang2023voyager,park2023generative,xi2023agentsurvey}; this is
straightforward when the underlying agent already produces a discrete,
human-readable trace. \TERIM{}'s named composition makes this
inspection possible without an additional decoding step, and we exercise it in
\cref{sec:llm-audit}.

\section{TERIM: Compositional Specialist Architecture}
\label{sec:method}

\subsection{Setup}

We model cooperative learning as a Dec-POMDP with global state
$s_t$, per-agent observations $o^i_t$, per-agent actions $a^i_t$,
and shared team reward $r_t$. We extend the standard formulation
with an explicit \emph{compositional layer} indexed by a finite set
$Z = \{1,\dots,K\}$ of named primitives. At each routing decision the team
selector samples a team-level primitive
\begin{equation}
z^{\mathrm{team}}_t \sim \pi_{\mathrm{sel}}(z \mid \{h^j_t\}_j; \theta_{\mathrm{sel}}),
\end{equation}
each agent then either executes the team primitive or deviates,
\begin{equation}
z^i_t \sim \pi_{\mathrm{dev}}(z \mid h^i_t, z^{\mathrm{team}}_t; \theta_{\mathrm{dev}}),
\end{equation}
where $\pi_{\mathrm{dev}}$ is biased toward $z^{\mathrm{team}}_t$ by a
learned persistence bias $\beta$, and the agent finally executes the
specialist policy indexed by its primitive,
$a^i_t \sim \pi_{z^i_t}(a \mid h^i_t; \theta_{z^i_t})$. The discrete
tuple $(z^{\mathrm{team}}_t, \{z^i_t\}_i)$ logged at every step is the
\emph{composition trace}.

\subsection{Architecture}
\label{sec:arch}

\begin{figure*}[t]
\centering
\resizebox{\textwidth}{!}{%
\begin{tikzpicture}[
    font=\small,
    >=Stealth,
    block/.style={rectangle, draw, rounded corners=2pt, align=center, inner sep=4pt},
    enc/.style={block, fill=blue!8, minimum width=20mm, minimum height=14mm},
    state/.style={block, fill=blue!4, minimum width=11mm, minimum height=7mm},
    sel/.style={block, fill=green!10, minimum width=28mm, minimum height=12mm},
    dev/.style={block, fill=yellow!15, minimum width=28mm, minimum height=14mm},
    zbox/.style={block, fill=green!4, minimum width=12mm, minimum height=7mm},
    head/.style={block, fill=orange!12, minimum width=26mm, minimum height=22mm},
    act/.style={block, fill=orange!4, minimum width=11mm, minimum height=7mm},
    crit/.style={block, fill=purple!10, minimum width=28mm, minimum height=12mm},
    audit/.style={block, fill=gray!15, minimum width=36mm, minimum height=14mm, font=\small\bfseries},
    curr/.style={block, fill=red!8, align=left, minimum width=46mm, font=\footnotesize},
    obs/.style={block, fill=white, minimum width=11mm, minimum height=7mm},
    arr/.style={->, thick},
    bus/.style={->, thick, blue!50!black},
    dot/.style={->, thick, dashed, gray},
]
\node[obs] (o)   at ( 0,   0) {$o^i_t$};
\node[enc] (enc) at ( 2.6, 0) {Shared\\GRU\\Encoder};
\node[state] (h) at ( 5.6, 0) {$h^i_t$};
\draw[arr] (o) -- (enc);
\draw[arr] (enc) -- (h);
\node[draw, circle, fill=blue!15, inner sep=1pt, minimum size=4mm] (agg) at (5.6, 2.2) {\scriptsize $\{h^j\}$};
\draw[bus] (h.north) -- (agg.south);
\node[sel] (sel) at (9.5, 2.2) {Team Selector\\$\pi_{\mathrm{sel}}(z \mid \{h^j\})$};
\node[zbox] (zt) at (13.5, 2.2) {$z^{\mathrm{team}}_t$};
\draw[arr] (agg) -- (sel);
\draw[arr] (sel) -- (zt);
\node[dev] (dev) at (9.5, -0.5)
    {Deviation\\$\pi_{\mathrm{dev}}(z \mid h^i, z^{\mathrm{team}}_t)$\\$+\, \beta\cdot\mathbf{1}[z=z^{\mathrm{team}}_t]$};
\node[zbox] (zi) at (13.5, -0.5) {$z^i_t$};
\draw[arr] (h) -- (dev);
\draw[arr] (zt.south) -- (zt.south |- dev.north);
\draw[arr] (dev) -- (zi);
\node[head] (heads) at (17.7, -0.5)
    {$K\!=\!4$ Specialist\\Decoders\\$\{\pi_k(a \mid h^i)\}_{k=1}^{4}$\\\FocusFire \,/\, \Kite\\\Chase \,/\, \Guard};
\node[act] (a) at (21.5, -0.5) {$a^i_t$};
\draw[arr] (zi) -- (heads);
\draw[arr] (h.east) to[out=-15, in=190] node[below=1pt, font=\scriptsize, pos=0.85] {$h^i_t$} (heads.west);
\draw[arr] (heads) -- (a);
\node[crit] (crit) at (9.5, -3.5) {Centralized Critic\\$V(s_t;\phi)$ \emph{(training only)}};
\draw[arr] (h.south) to[out=-90, in=160] (crit.west);
\node[audit] (audit) at (18.5, -3.5) {Composition Trace\\$(z^{\mathrm{team}}_t,\, \{z^i_t\}_{i=1}^{N})$};
\draw[dot] (zt.east) to[out=0, in=90] ([xshift=-6mm]audit.north);
\draw[dot] (zi.south) to[out=-90, in=120] ([xshift=4mm]audit.north);
\node[curr] (curric) at (17.7, 2.7)
    {\textbf{Compositional Curriculum}\\
     $W_k$ (warmup): lock $z\!=\!k$, train $\pi_k$\\
     \quad with shaping $r_k(s_t,a_t)$.\\
     $P_5$ (joint): unlock all heads.};
\draw[dot] (curric.south) -- (heads.north);
\node[font=\footnotesize\itshape, below=14mm of enc] {(repeated for each agent $i \in \{1,\dots,N\}$)};
\end{tikzpicture}}
\caption{\TERIM{} architecture (single-agent slice; the encoder,
deviation head, and specialist decoders are evaluated per agent and
share parameters across agents). The shared GRU encodes observation
$o^i_t$ into hidden state $h^i_t$. The team selector composes a
team-level primitive $z^{\mathrm{team}}_t$ from the joint hiddens
(blue ``bus'' arrow indicates aggregation across agents). The
per-agent deviation head conditions on $h^i_t$ and
$z^{\mathrm{team}}_t$ and is biased toward the team decision by
persistence bias $\beta$. The chosen primitive $z^i_t$ routes the
agent to one of $K{=}4$ specialist decoders. The shaded
\emph{Composition Trace} box marks the discrete tuple logged at
every step (dashed arrows). The red callout indicates that each
specialist decoder is bootstrapped through a dedicated reward-shaped
warmup before joint composition opens.}
\label{fig:architecture}
\end{figure*}
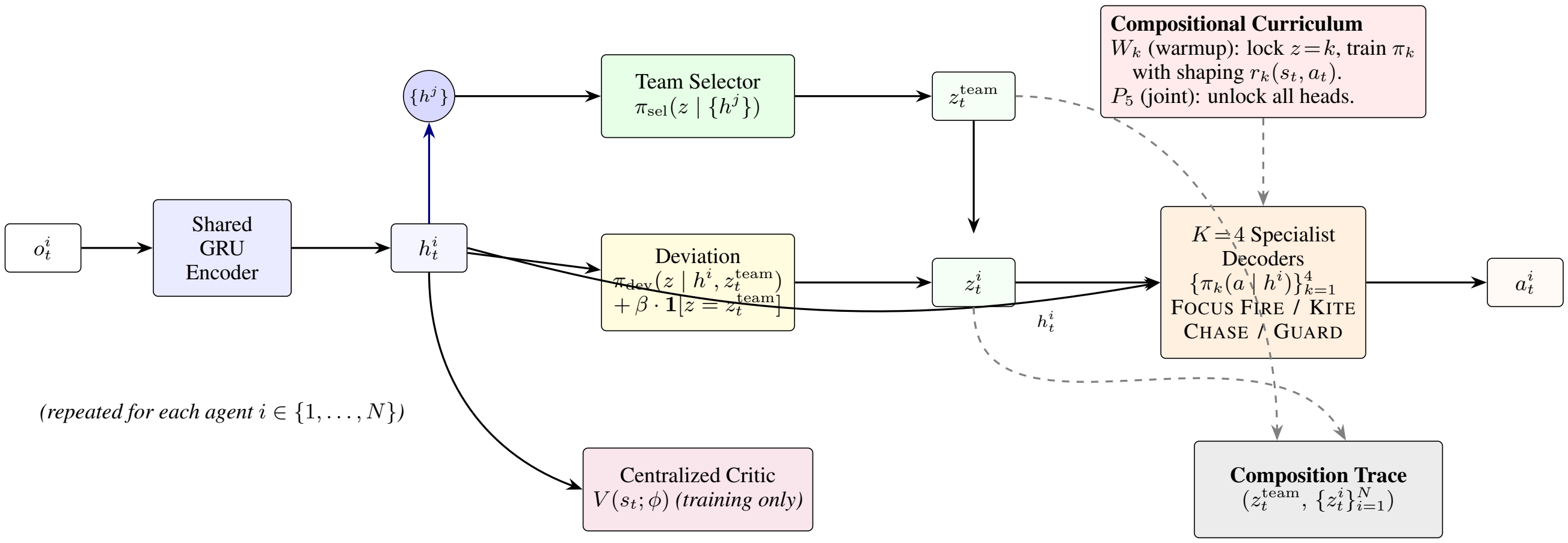

\TERIM{} consists of four components (\cref{fig:architecture}). A
\emph{shared GRU encoder} maps per-agent observations to hidden states
$h^i_t \in \mathbb{R}^d$ using a chunk-based recurrent training scheme
($L=10$). $K=4$ \emph{independent specialist policy decoders}
$\{\pi_k\}_{k=1}^{K}$ map $h^i_t$ to action logits over $|A|$ actions;
the four named primitives are \FocusFire, \Kite, \Chase, and \Guard.
A \emph{two-stage hierarchical selector} first composes a team-level
primitive from the concatenation of all agent hidden states, then
applies a per-agent deviation mechanism with learned persistence bias
$\beta$ (initialized to $2.0$). A \emph{centralized critic} aggregates
encoded agent states into a value estimate via flatten-based pooling
(used only at training time). All anti-collapse and curriculum
mechanisms below are themselves ablated in \cref{sec:ablation}.

\subsection{Compositional Curriculum}
\label{sec:curriculum}

Training proceeds in two phases. In each \emph{warmup} stage $W_k$
($k \in Z$), the selector is locked to primitive $k$ and all agents
execute $\pi_k$ under the augmented reward
$\tilde{r}_t = r_t + \lambda\, r_k(s_t, a_t)$, where $r_k$ is a
hand-designed shaping that encodes the named primitive: $r_{\text{FF}}$
rewards attacking the lowest-HP enemy and persisting on the same target, $r_{\text{K}}$
rewards engagement at range with a proximity penalty, $r_{\text{C}}$
rewards reducing distance to the nearest enemy, and $r_{\text{G}}$
rewards proximity to the lowest-HP ally (full intent
descriptions in \cref{app:shaping}). The warmup stages are
\emph{compositional priors}: each parameter slice is initialized to
behave as the named primitive before any composition is attempted.

In the \emph{joint} phase $P_5$, the selector is unlocked, all heads
compete for usage. In the compact full model, head-specific reward shaping remains active throughout joint training: the team receives the average shaping bonus across living agents, scaled by 0.2. In both no-curriculum conditions, all 8M budgeted steps are joint training with shaping disabled. These contrasts therefore change both warmup and the reward used in joint training. The training implementation includes a generalized Jensen--Shannon diversity term
$\mathcal{L}_{\mathrm{div}} = -\alpha\,\frac{1}{K}\sum_{k}
D_{\mathrm{KL}}(\pi_k \,\|\, \bar{\pi})$ with
$\bar{\pi} = \frac{1}{K}\sum_k \pi_k$ is added to the minimized loss. Here $\pi_k$ is the softmax of the unmasked action logits of head $k$. The term is evaluated at the last timestep of each recurrent training chunk and averaged across agents and batch elements. Its negative sign rewards divergence when $\alpha>0$. The JS weight rises logistically toward 0.1, reaching 0.05 at 2M global steps, near the transition to joint routing. This schedule gives heads time to learn their named shaping objectives before increasing the incentive for their action distributions to stay distinct. The continuing shaping bonus supplies the behavior-specific signal during joint adaptation. Two anti-collapse interventions further
support stable composition: an annealed $\varepsilon$-greedy
intervention on the team selector ($0.15 \to 0.03$) and a starvation
floor that boosts heads whose recent usage falls below $5\%$.

\subsection{Forced-Head Diagnostic Protocol}

After training, we evaluate each specialist in isolation by locking
all agents to a single primitive $k$ for an entire episode (200
episodes per primitive per seed). The resulting forced-head win
rate, same-target percentage, mean distance to the nearest enemy,
and mean distance to the lowest-HP ally test whether the named
primitives still exhibit the intended behavioral semantics after
joint training.

\section{Experiments}
\label{sec:experiments}

\subsection{Setup}

All experiments use SMACv2 Protoss scenarios with randomized unit
compositions and starting positions; primary evaluation is
\texttt{protoss\_5\_vs\_5}. Base hyperparameters follow
\citet{yu2022mappo}. The compact ablation variant uses hidden
dimension $d=64$, 16 parallel environments, 256-step rollouts,
minibatch size 4096, and 8M total environment steps. The interaction-matched
MAPPO baseline (\cref{sec:mappo}) uses the same environment-step budget. The curated
$d=256$ case study used for \cref{tab:forced_behavior} and the LLM
audit (\cref{sec:llm-audit}) trains for 10M steps. All ablation and
baseline cells are averaged over three seeds (42, 123, 456) for
both training and forced-head evaluation. Full hyperparameters are
in \cref{app:hyperparams}.

\subsection{Compositional Decomposition: Ablation Suite}
\label{sec:ablation}

\begin{figure*}[t]
\centering
\includegraphics[width=\textwidth]{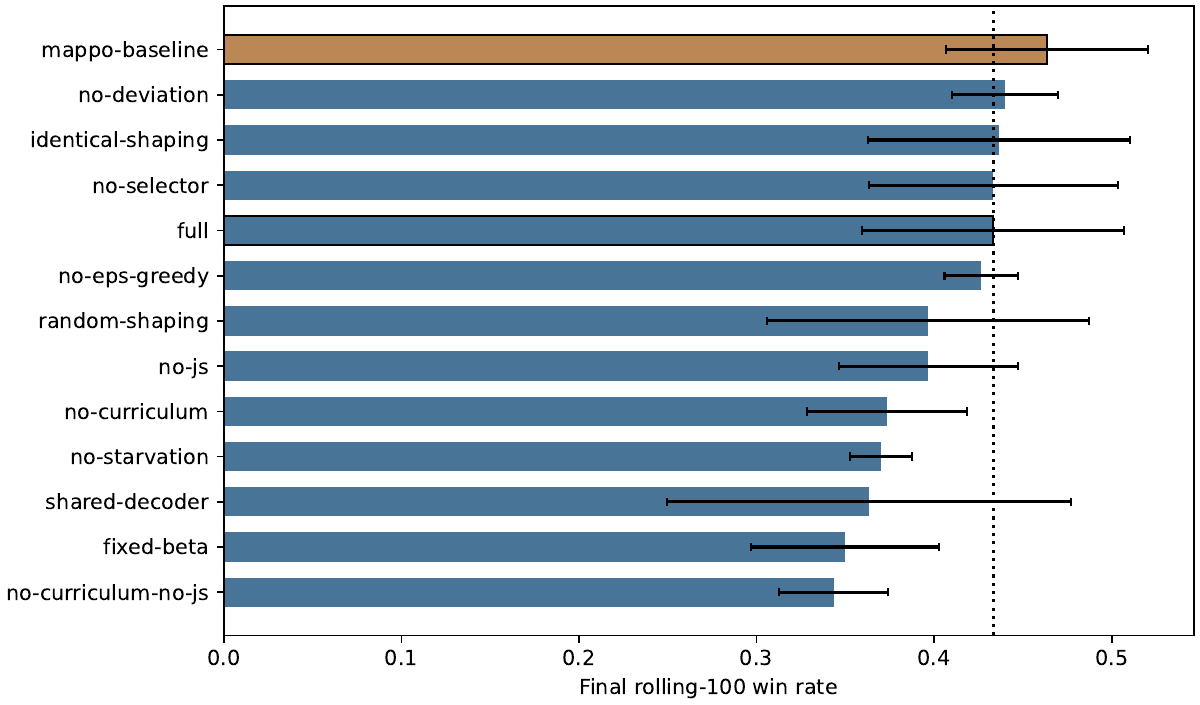}
\caption{Ablation sweep on SMACv2 Protoss 5v5, sorted by mean final
win rate. Bars show mean over three seeds; horizontal whiskers show
one sample standard deviation. The \TERIM{} \texttt{full}
configuration and the interaction-matched MAPPO baseline are highlighted
with a black border; the dotted vertical line marks the \TERIM{}
\texttt{full} mean. Most pairwise differences are small relative to
the seed envelope.}
\label{fig:ablation_winrate}
\end{figure*}

\Cref{tab:ablation_full} reports the full 12-condition ablation suite,
including single-component ablations and combined or alternative configurations. The run labels containing \texttt{no-js} denote removal of the diversity term defined in \cref{sec:curriculum}. \Cref{fig:ablation_winrate} visualizes the same data sorted
by mean win rate. The most important observation is that most
single-mechanism differences are small relative to seed noise: the cluster at the bottom of the chart (\texttt{no-curriculum-no-js},
\texttt{fixed-beta}, \texttt{shared-decoder}) has lower observed means than the
\TERIM{} \texttt{full} configuration. We therefore describe
results in the language of \emph{associations} rather than confirmed
causal differences.

\begin{table*}[t]
\caption{Ablation suite on SMACv2 Protoss 5v5 ($d=64$), three seeds
(42, 123, 456) for both training and forced-head evaluation. WR is
the final rolling-100 win rate, mean $\pm$ sample std across seeds;
MaxHd is the fraction of per-agent assignments at scheduled routing decisions allocated to the most-used
head; EffHds is the effective number of active heads ($e^H$ where
$H$ is head-usage entropy); Dev is per-agent deviation rate.
MaxHd, EffHds, and Dev average the final ten logged cumulative joint-phase summaries per seed, then average across seeds. Forced-head WR columns lock all agents to one primitive for an
entire episode (200 episodes per head per seed). Bold marks the highest observed mean in the WR and forced-head WR columns; \texttt{identical-shaping} is excluded
from the per-head bold candidates because its slot labels are
arbitrary by construction (all four warmups use the FocusFire
shaping). Dev is descriptive and not bolded.}
\label{tab:ablation_full}
\centering
\setlength{\tabcolsep}{3pt}
\small
\begin{tabular}{l c c c c c c c c}
\toprule
Ablation & WR (mean $\pm$ std) & MaxHd & EffHds & Dev & FF & Kite & Chase & Guard \\
\midrule
\texttt{full} & 0.433\,$\pm$\,0.074 & 0.310 & 3.93 & 0.647 & 0.440 & 0.403 & 0.377 & 0.355 \\
\midrule
\multicolumn{9}{l}{\textit{Curriculum axis}} \\
\texttt{no-curriculum} & 0.373\,$\pm$\,0.045 & 0.282 & 3.97 & 0.638 & 0.378 & 0.332 & 0.337 & 0.372 \\
\texttt{no-js} & 0.397\,$\pm$\,0.050 & 0.318 & 3.90 & 0.637 & 0.447 & 0.322 & 0.365 & 0.343 \\
\texttt{no-curriculum-no-js} & 0.343\,$\pm$\,0.031 & 0.275 & 3.98 & 0.621 & 0.327 & 0.362 & 0.322 & 0.368 \\
\midrule
\multicolumn{9}{l}{\textit{Shaping content axis}} \\
\texttt{identical-shaping} & 0.437\,$\pm$\,0.074 & 0.313 & 3.94 & 0.638 & 0.417 & 0.485 & 0.453 & 0.437 \\
\texttt{random-shaping} & 0.397\,$\pm$\,0.091 & 0.296 & 3.95 & 0.648 & 0.450 & \textbf{0.463} & 0.375 & 0.403 \\
\midrule
\multicolumn{9}{l}{\textit{Anti-collapse axis}} \\
\texttt{no-starvation} & 0.370\,$\pm$\,0.017 & 0.366 & 3.78 & 0.651 & 0.495 & 0.380 & 0.370 & 0.382 \\
\texttt{no-eps-greedy} & 0.427\,$\pm$\,0.021 & 0.307 & 3.93 & 0.503 & 0.500 & 0.432 & \textbf{0.462} & 0.442 \\
\midrule
\multicolumn{9}{l}{\textit{Selector and decoder axis}} \\
\texttt{no-selector} & 0.433\,$\pm$\,0.070 & 0.358 & 3.80 & 0.677 & 0.457 & 0.408 & 0.413 & 0.423 \\
\texttt{shared-decoder} & 0.363\,$\pm$\,0.114 & 0.308 & 3.92 & 0.643 & 0.392 & 0.375 & 0.405 & 0.395 \\
\midrule
\multicolumn{9}{l}{\textit{Deviation axis}} \\
\texttt{fixed-beta} & 0.350\,$\pm$\,0.053 & 0.331 & 3.85 & 0.628 & 0.428 & 0.350 & 0.362 & 0.385 \\
\texttt{no-deviation} & \textbf{0.440}\,$\pm$\,0.030 & 0.452 & 3.53 & 0.000 & \textbf{0.520} & 0.458 & 0.440 & \textbf{0.482} \\
\bottomrule
\end{tabular}
\end{table*}

\paragraph{Curriculum and task performance.}
Removing warmup and shaping (\texttt{no-curriculum}) drops mean WR by
$\sim$6 percentage points; removing both curriculum and the diversity
regularizer (\texttt{no-curriculum-no-js}) yields the
lowest mean WR in the suite (0.343). With the diversity term removed, forced-head Kite WR was 0.322, compared with 0.403 for the full model. This comparison measures standalone task performance. The same contrast gives team WRs of 0.397 without JS and 0.433 with scheduled JS. It tests the scheduled term as a whole. Isolating the schedule would require an active constant-weight control, and testing forgetting would require behavioral measurements before and after joint training.

\paragraph{Shaping content matters for composition semantics.}
\texttt{identical-shaping} (mean WR 0.437) reaches similar aggregate
WR to \texttt{full} (0.433) and to \texttt{random-shaping} (0.397),
although the three-seed comparison cannot isolate the contribution of the warmup schedule.
However, the \emph{semantic content} of the shapings is what makes
the composition interpretable: with identical shapings the four slot
labels are arbitrary, so an operator cannot meaningfully ask which
primitive an agent is executing. Compositional structure and
compositional semantics are dissociable axes.

\paragraph{Forced-head WR ordering is consistent with intended priors.}
The forced-head columns of \cref{tab:ablation_full} show the
\TERIM{} \texttt{full} cross-seed mean ordering FocusFire $\geq$ Kite
$>$ Chase $\approx$ Guard. Per-seed orderings vary in the lower
positions across the three seeds, reflecting the seed-level noise
discussed throughout, but FocusFire is the strongest forced-head
specialist on every seed. That the most-defensive primitive is among
the weakest as a single-primitive policy is expected and does
\emph{not} indicate failed training: a purely defensive primitive
that never commits to attacking will lose against an active opponent.
The ordering supports the interpretation that the heads differ in standalone task performance; this does not establish
behavioral distinctness. The
\texttt{identical-shaping} forced-head columns are not interpretable
in this sense; their win rates do not establish whether the heads converge to the
same underlying behavior.

\paragraph{Composition mechanisms and observed usage.}
Removing the starvation floor (\texttt{no-starvation}) is associated
with reduced effective head usage (3.78 vs 3.93) and higher max-head
share (36.6\% vs 31.0\%), indicating concentrated routing. The observed deviation rate was 0.503 for \texttt{no-eps-greedy} and 0.647 for \texttt{full}. The \texttt{no-selector} condition reached the same rounded mean WR as \texttt{full} (0.433), with MaxHd 35.8\% and EffHds 3.80. These usage metrics describe final per-agent head assignments. In \texttt{no-selector}, the base team proposal is sampled uniformly from the allowed heads. The learned agent-level deviation stage remains active. Exploration and starvation overrides can replace the proposal and assign the chosen head to every agent. Uniform base proposals therefore allow nonuniform final assignments.

\paragraph{Independent decoders versus shared decoder.}
Tying all four primitive slots to a single shared MLP
(\texttt{shared-decoder}) reduces mean WR to 0.363 with the largest
seed envelope ($\sigma=0.114$). The mean gap to \texttt{full}
(0.070) is comparable in magnitude to either condition's std, and
should not be over-interpreted from three seeds, but it is the
direction one would expect if independent decoders are required to
host distinct compositional primitives.

\paragraph{Deviation mechanism: descriptive results.}
Removing per-agent deviation entirely (\texttt{no-deviation}) yields
the highest mean WR in the suite (0.440), the highest forced-head
WR for two of four primitives (excluding identical-shaping), and the most concentrated head
usage (MaxHd 45.2\%, EffHds 3.53). The trade-off is the loss of
per-agent compositional granularity in the trace. Fixing $\beta$
rather than learning it (\texttt{fixed-beta}) yields the lowest
mean WR among single-mechanism ablations (0.350). The comparison measures outcomes after training each configuration. It leaves open whether a particular deviation helped or hurt the team.

\subsection{Interaction-Matched MAPPO Comparison}
\label{sec:mappo}

To establish what compositional decomposition costs in
mean WR, we compare to an interaction-matched MAPPO baseline at a matched
environment-step budget (16 envs, 256-step rollouts, 8M steps, three seeds),
implementing the main MAPPO ingredients in our SMACv2 wrapper (full
description in \cref{app:mappo}). The archived MAPPO wrapper disables the SMACv2 last-action observation feature, while the TERIM wrapper enables it. At the last logged rolling-100 measurement for each seed, MAPPO reached 0.480, 0.400, and 0.510 (seeds 42, 123, and 456), giving $0.463 \pm 0.057$ (mean and sample standard deviation). TERIM reached $0.433 \pm 0.074$. The observed difference of 0.030 includes differences in observation settings and training objectives. Learning curves for both
methods (with the warmup stages visible in the \TERIM{} panel) are
shown in \cref{app:learning_curves}. We do not establish that MAPPO is
significantly better at this sample size; the present comparison does not establish equivalence or a reliable
performance difference relative to the shared-policy baseline.

\begin{table*}[t]
\caption{Same-wrapper MAPPO baseline comparison on SMACv2 Protoss 5v5
at matched environment-step budgets. Both methods use 16
parallel environments, 256-step rollouts, and 8M total environment
steps over three seeds (42, 123, 456). The published Ellis et al.
result is included only as a literature reference because it uses a
different high-epoch optimization regime.}
\label{tab:baselines}
\centering
\setlength{\tabcolsep}{4.5pt}
\small
\begin{tabular}{l c c c c c c c}
\toprule
Method & Hidden $d$ & Params & Steps & Epochs/upd. & Heads & Trace & Win Rate \\
\midrule
\multicolumn{8}{l}{\textit{Literature reference}} \\
MAPPO \citep{ellis2023smacv2} & 64 & $\sim$24K & 10M & 20\,+\,20 & 1 & $\times$ & $\sim 0.65$ \\
\midrule
\multicolumn{8}{l}{\textit{Same-wrapper, matched environment-step budgets, 3 seeds (this work)}} \\
MAPPO baseline & 64 & $\sim$24K & 8M & 5\,+\,5 & 1 & $\times$ & $0.463 \pm 0.057$ \\
\TERIM{} \texttt{full} & 64 & 141K & 8M & 5 & 4 & $\checkmark$ & $0.433 \pm 0.074$ \\
\bottomrule
\end{tabular}
\end{table*}

\subsection{Behavioral Diagnostics of Specialists}
\label{sec:behavioral}

For the compact model, the same-target statistic is the fraction of attacks directed at the modal target, pooled over steps with at least two attackers. The weakest-ally proxy uses the minimum health-plus-shield entry, including fallen allies. The evaluator sums distances from the other agents to that entry and divides by the agent count accumulated for the nearest-enemy statistic. It is therefore a proxy for spatial arrangement and does not directly measure protection of a living teammate. Head-specific environment seeds also mean that the forced-head evaluations use different scenario draws.

\begin{figure*}[t]
\centering
\includegraphics[width=\textwidth]{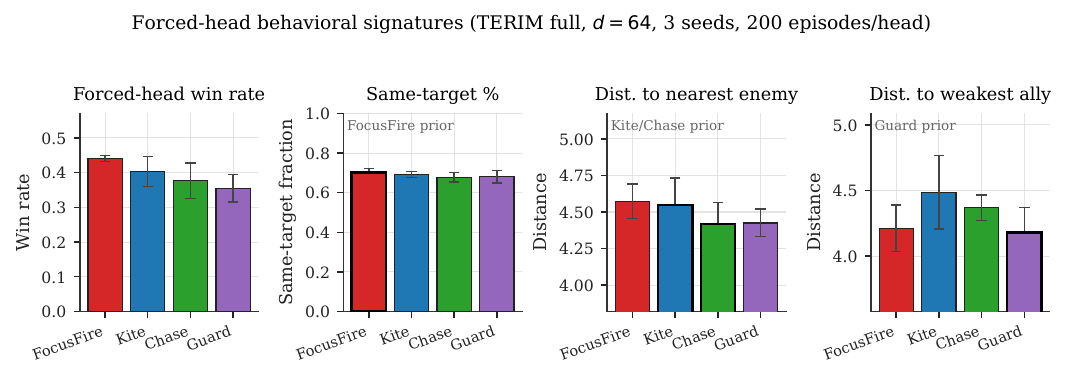}
\caption{Forced-head behavioral signatures on the \TERIM{}
\texttt{full} configuration ($d=64$, 3 seeds, 200 episodes per
primitive per seed). Bars show cross-seed mean and one sample
standard deviation. Within each panel, the primitive whose reward
shaping encodes that diagnostic is outlined. The proxy orderings provide partial evidence of alignment with the
intended compositional priors; they do not establish behavioral semantics.}
\label{fig:forced_head}
\end{figure*}

A central question for any compositional architecture is whether the
named primitives retain their intended semantics after joint
composition. \Cref{fig:forced_head} shows multi-seed forced-head
behavioral signatures on the \TERIM{} \texttt{full} configuration at
$d=64$. The win-rate panel exhibits the FocusFire-leading ordering
discussed above; the same-target panel shows FocusFire as the
primitive with the highest target concentration; the distance
panels indicate that Chase maintains the smallest distance to the
nearest enemy among the active-engagement primitives (FocusFire,
Kite, Chase) and that Guard maintains the smallest distance to the
weakest ally. All four diagnostics carry seed-level noise comparable
to the cross-head spread, so we treat these as suggestive multi-seed
evidence of partial alignment after training with continued shaping.

\Cref{tab:forced_behavior} reports the corresponding diagnostics on
a curated single-seed $d=256$ run. FocusFire had the highest same-target fraction (0.734). Chase was closest to the nearest enemy among FocusFire, Kite, and Chase, although Guard was closer overall (4.32 versus 4.49 for Chase). The weakest-ally distance ordering also differed from the multi-seed result: FocusFire was closest (4.32), followed by Guard (4.56). Thus the Guard proximity result from the compact model did not recur in this checkpoint. \Chase{} achieves a forced-head WR of 0.590 on this
curated model, with a team-selector usage proportion of approximately 0.27. These
quantities measure different properties and do not establish underuse.

\begin{table}[t]
\caption{Forced-head behavioral diagnostics on a curated single-seed
\TERIM{} $d=256$ model after 10M steps (200 episodes per primitive,
all five agents locked to one specialist). Single seed; not a primary
multi-seed result.}
\label{tab:forced_behavior}
\centering
\setlength{\tabcolsep}{3pt}
\small
\begin{tabular}{l c c c c}
\toprule
Head & Forced WR & Same-target \% & $d_{\text{enemy}}$ & $d_{\text{ally}}$ \\
\midrule
\FocusFire & 0.515 & \textbf{0.734} & 4.61 & 4.32 \\
\Kite      & 0.465 & 0.684 & 4.54 & 4.62 \\
\Chase     & \textbf{0.590} & 0.695 & 4.49 & \textbf{4.86} \\
\Guard     & 0.475 & 0.666 & 4.32 & 4.56 \\
\bottomrule
\end{tabular}
\vspace{2pt}
\end{table}

\subsection{Illustrative LLM Analysis of Composition Traces}
\label{sec:llm-audit}

Because the composition trace is discrete and human-readable by
construction, it can be ingested directly by a general-purpose
language model with no additional decoding step. We demonstrate this
on ten test-mode episodes (5 won, 5 lost) of the curated $d=256$
model. Each episode trace (per-step team primitive, per-agent
primitive, deviation flags, actions, agent and enemy HP, positions,
and minimum distance to any live enemy) is submitted as a single
JSON document to a frontier-class language model (here Anthropic's
\texttt{claude-opus-4-5}) with a fixed system prompt that names the
four primitives, summarizes their reward semantics, and instructs
the analyst to (i) assess team-strategy transitions for tactical
plausibility, (ii) assess per-agent deviations for tactical
sensibility, (iii) diagnose failure modes in lost episodes, and
(iv) explicitly issue a no-pattern verdict if the trace shows no
meaningful structure. The full system prompt and pipeline are in
\cref{app:llm}. Per-episode wall-clock latency averages 43 seconds
and the total cost for ten episodes is single-digit US dollars,
placing the pipeline well within the budget of post-hoc inspection.

\paragraph{Qualitative observations on switching and deviation.}
Across all ten episodes the analyst characterizes team-strategy
transitions in the inspected traces as frequent and weakly correlated
with observable tactical state, and per-agent deviation as high
(typically 3--5 of 5 agents deviating per timestep) and tactically
unmotivated. Representative phrasings include ``per-agent deviations
actively sabotage team coordination'' (Episode 5, lost) and
``strategy switching is too frequent to be tactically meaningful''
(Episode 1, lost). The analyst was given an explicit no-pattern
verdict option but did not exercise it; in every episode it
identified some local structure while consistently characterizing
the trace-level structure as noisy.

\paragraph{Scope of the audit.}
The analyst flagged frequent deviations as potentially disruptive in the ten episodes inspected. The compact-model ablation addresses a different question: after training with deviation disabled, mean WR was 0.440, compared with 0.433 for the full model across three seeds. Neither comparison estimates what would have happened if an agent had followed the team choice at a specific flagged timestep.

\section{Discussion}
\label{sec:discussion}

\paragraph{Compositional separation as a design principle.}
The four locked warmup stages give each decoder an explicit training objective before the selector opens. In the compact ablation, removing both curriculum and diversity regularization yielded the lowest mean WR (0.343) while retaining 3.98 effective heads out of four, compared with 3.93 for the full model. Routing remained broadly distributed in both conditions. The usage counts describe how often slots were selected. Assessing what each slot learned requires separate behavioral diagnostics.

\paragraph{What the composition trace provides and what it does not.}
The trace records, at every step, the named primitive proposed by
the team selector and the named primitive actually executed by each
agent. The variables are categorical and human-readable, so an
operator can ask ``which primitive is agent~3 currently executing?''
and receive a categorical routing label, and a downstream tool (such as the
LLM analyst above) can produce episode-level summaries. The trace
does \emph{not} explain why the selector chose a particular
primitive in a particular state, nor does it certify that a
primitive labeled \Kite{} is in fact kiting; that question is the
subject of the forced-head diagnostics in \cref{sec:behavioral}. The
trace provides \emph{structural accountability}, not full mechanistic
interpretability of the underlying neural composition.

\paragraph{Limitations.} Three seeds at a sample standard deviation
of $\sim 0.07$ cannot distinguish single-condition contrasts of a
few percentage points from seed noise; we describe results as
associations. The forced-head case study at $d=256$ is single-seed.
The LLM audit uses ten episodes, one model, and one prompt, without a
blinded or alternative-representation control; the resulting tactical judgments remain hypotheses. The effect of individual deviations on team outcomes was not measured.

\paragraph{Cross-scale transferability of the compositional
decomposition.}
A compositional architecture should ideally produce primitives that
generalize beyond the training distribution. As a preliminary single-seed observation (Appendix F, Table 5), MHSA-encoder variants appeared to adapt better after transfer to 10v10 under continued training, compared to the GRU-encoder variant. Because these runs were exploratory and not part of the controlled multi-seed suite, we treat this as suggestive rather than conclusive. These observations do not isolate the effects of encoder or critic
architecture. Multi-seed validation of this transfer
signal at multiple team sizes is left to future work.

\section{Conclusion}

We presented \TERIM{} as an empirical testbed for studying
curriculum-induced compositional decomposition of cooperative MARL
policies into named, dynamically composed specialist primitives. In
the regime studied, \TERIM{} reaches mean win rate within the seed
envelope of an interaction-matched MAPPO baseline ($0.433 \pm 0.074$ vs
$0.463 \pm 0.057$ over three seeds), under a matched interaction budget. These results do not establish
performance equivalence. Forced-head diagnostics indicate that the
learned primitives exhibit spatial and targeting signatures partially
aligned with their intended behaviors. An illustrative LLM-mediated audit
illustrates episode-level inspection of team and per-agent routing decisions.
The current results also expose limitations: the utility of learned routing
remains unresolved, and the larger-model behavioral case study and
LLM audit remain single-seed. We see \TERIM{} as a useful empirical step toward
auditable compositional cooperative policies, with stronger
performance claims and broader generalization left to future work.

\section*{Impact Statement}
This paper presents work whose goal is to advance the field of
machine learning. There are many potential societal consequences of
our work, none which we feel must be specifically highlighted here.
Beyond the standard considerations, we note that auditable
compositional architectures of the kind studied in this paper are
intended to support, rather than replace, human oversight of
multi-agent autonomous systems; the discrete composition trace is
an inspection aid and does not itself certify safe behavior.

\bibliography{refs}
\bibliographystyle{icml2026}

\newpage
\appendix
\onecolumn

\section{Hyperparameters}
\label{app:hyperparams}

\Cref{tab:hyperparams} lists the hyperparameters used for the
compact \TERIM{} variant ($d=64$, ablation suite). The curated
single-seed $d=256$ case study uses the same training schedule with
10M total environment steps.

\begin{table}[h]
\caption{Hyperparameters for the compact \TERIM{} variant ($d=64$,
ablation suite). The curated $d=256$ case study uses the same
training schedule with 10M total environment steps.}
\label{tab:hyperparams}
\centering
\small
\begin{tabular}{l l}
\toprule
Parameter & Value \\
\midrule
\multicolumn{2}{l}{\textbf{PPO}} \\
Learning rate & $5 \times 10^{-4}$ \\
LR schedule & Linear decay within each stage \\
Clip $\epsilon$ & 0.2 \\
PPO epochs & 5 \\
GAE $\lambda$ & 0.95 \\
Discount $\gamma$ & 0.99 \\
\midrule
\multicolumn{2}{l}{\textbf{Loss}} \\
Value loss coef & 0.5 \\
Entropy coef & 0.01 \\
Selector loss coef & 0.5 \\
Generalized JS diversity coef & 0.1 (max) \\
\midrule
\multicolumn{2}{l}{\textbf{Compute (compact, $d=64$)}} \\
Parallel envs & 16 \\
Rollout length & 256 \\
Minibatch size & 4096 \\
Gradient clip & 10.0 \\
GRU chunk length & 10 \\
\midrule
\multicolumn{2}{l}{\textbf{Architecture}} \\
GRU hidden dim ($d$) & 64 (ablation), 256 (curated case study) \\
Specialist heads $K$ & 4 \\
Persistence bias $\beta$ & 2.0 (learned) \\
Compositional horizon & 30 steps \\
\midrule
\multicolumn{2}{l}{\textbf{Anti-collapse}} \\
$\varepsilon$-greedy selector & $0.15 \rightarrow 0.03$ (annealed) \\
Starvation floor & 5\% minimum usage \\
\midrule
\multicolumn{2}{l}{\textbf{Curriculum}} \\
Warmup stages & 4 ($W_1$ through $W_4$) \\
Steps per warmup & $5 \times 10^{5}$ \\
Joint training steps & $\sim 6 \times 10^{6}$ (ablation) \\
Total steps & $\sim 8 \times 10^{6}$ (ablation), $\sim 10 \times 10^{6}$ (curated) \\
Shaping coefficient $\lambda$ & 0.2 \\
Scenario & \texttt{protoss\_5\_vs\_5} \\
\bottomrule
\end{tabular}
\end{table}

\section{Reward-Shaping Functions}
\label{app:shaping}

Each compositional primitive is bootstrapped by a dedicated shaping
function $r_k$ added to the team reward during warmup with fixed
coefficient $\lambda = 0.2$. The compact full run also applies these bonuses during joint training.

The four shaping functions below describe the behavioral intent
each warmup stage installs; the implementation realizes this intent
through piecewise thresholds (full source available with the code
release).

\paragraph{\FocusFire.} Bonus for selecting the lowest-HP enemy as
target and persisting on the same target across consecutive
timesteps, encouraging multiple agents to converge on a single
weak target.

\paragraph{\Kite.} Bonus for engaging an enemy (selecting an attack
target) while maintaining or increasing distance to the nearest
enemy, with a small penalty for proximity below an attack-range
threshold.

\paragraph{\Chase.} Bonus for reducing distance to the nearest
live enemy, combined with a small bonus for engaging that enemy.

\paragraph{\Guard.} Bonus for proximity to the lowest-HP ally,
with an additional bonus when an attack target is also proximate
to that ally (interpretable as area defense around a wounded
teammate).

\section{Interaction-Matched MAPPO Implementation}
\label{app:mappo}

The interaction-matched MAPPO baseline reimplements the shared-parameter
GRU actor and centralized GRU critic of \citet{ellis2023smacv2}
with the following components, using the lower-epoch interaction-matched
regime described in the experiments section.
\begin{itemize}[leftmargin=1.5em,topsep=2pt,itemsep=2pt]
  \item \textbf{Actor.} $\mathrm{Linear}(o_i \,|\, \mathrm{agent\_id})
    \rightarrow \mathrm{ReLU} \rightarrow \mathrm{GRUCell}(64)
    \rightarrow \mathrm{Linear}(|A|)$. Orthogonal init, final layer
    init gain 0.01, action distribution masked with available actions
    before softmax.
  \item \textbf{Critic.} $\mathrm{Linear}([s \,|\, o_i \,|\,
    \mathrm{agent\_id}]) \rightarrow \mathrm{ReLU} \rightarrow
    \mathrm{GRUCell}(64) \rightarrow \mathrm{PopArt}(1)$. Per-agent
    value estimates aggregated by alive-mean for the joint
    advantage.
  \item \textbf{Optimizers.} Separate Adam for actor (lr
    $5\times10^{-4}$) and critic (lr $10^{-3}$), $\epsilon = 10^{-5}$,
    $\gamma = 0.99$, $\lambda_{\mathrm{GAE}} = 0.99$.
  \item \textbf{PPO.} Clip $\epsilon = 0.2$, ratio capped at
    $\exp(16)$, masked entropy coefficient $10^{-3}$, joint
    log-probabilities summed over alive agents.
  \item \textbf{Normalizations.} Running observation normalization
    (alive-masked), batch advantage normalization, PopArt value
    normalization with $\beta = 0.99999$.
  \item \textbf{Schedule.} Linear actor LR decay over total steps;
    fresh actor and critic hidden states reset per episode.
  \item \textbf{Observation construction.} MAPPO appends an agent identifier to its input. The wrapper sets \texttt{obs\_last\_action=False} for MAPPO and \texttt{True} for the compact TERIM suite.
  \item \textbf{Compute.} 16 parallel envs, 256-step rollouts, 5
    actor + 5 critic epochs per update; 8M environment steps over
    three seeds (42, 123, 456).
\end{itemize}

\section{Learning Curves}
\label{app:learning_curves}

\begin{figure}[h]
\centering
\includegraphics[width=\linewidth]{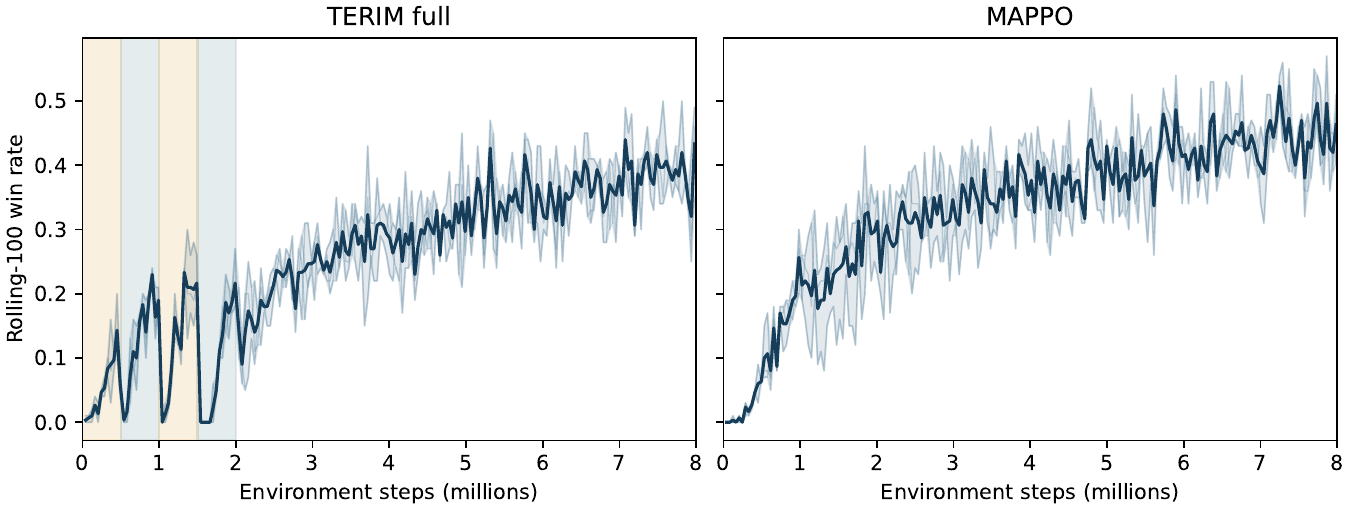}
\caption{Rolling-100 win rate over training for the \texttt{full}
\TERIM{} ablation (left) and the interaction-matched MAPPO-style baseline
(right), at matched environment-step budgets (16 envs, 256-step rollouts, 8M steps,
3 seeds). Light lines are individual seeds; the bold line is the
cross-seed mean and the shaded band is the seed envelope.}
\label{fig:learning_curves}
\end{figure}

\Cref{fig:learning_curves} shows rolling-100 win rate over training
for the \texttt{full} \TERIM{} ablation and the interaction-matched MAPPO
baseline. The shaded vertical regions in the \TERIM{} panel mark the
four reward-shaped warmup stages ($W_1$ through $W_4$); joint
composition ($P_5$) begins at approximately $2$M steps.

\section{Head-Usage Distribution and Collapse Axis}
\label{app:head_usage}

\begin{figure}[h]
\centering
\includegraphics[width=\linewidth]{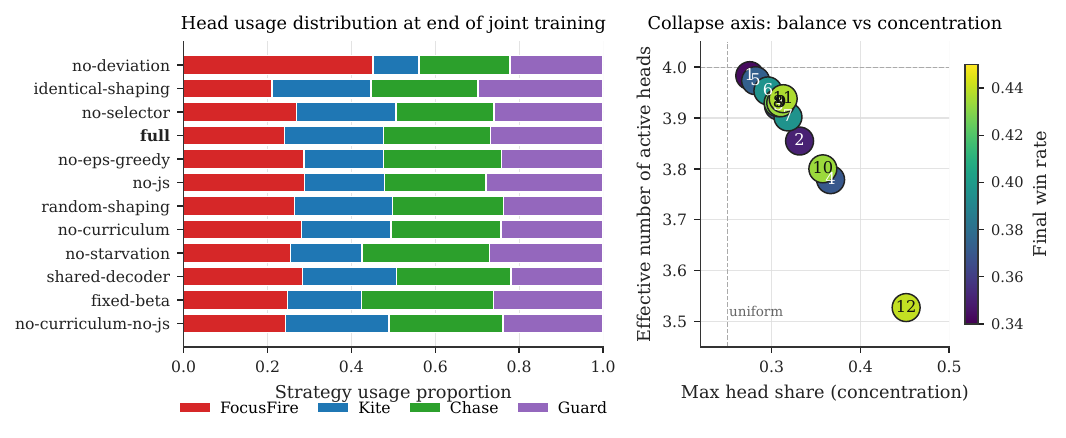}
\caption{Compositional structure across the ablation suite. Left:
stacked bar chart of strategy usage proportions
($s_0=$\FocusFire, $s_1=$\Kite, $s_2=$\Chase, $s_3=$\Guard) at the
end of joint training, averaged over the three seeds and ordered by
mean final win rate. Right: collapse axis plotting max-head share
against effective number of active heads, colored by mean final
win rate; the dashed lines mark the uniform-usage point. Numbered
points correspond to (1)~\texttt{no-curriculum-no-js},
(2)~\texttt{fixed-beta}, (3)~\texttt{shared-decoder},
(4)~\texttt{no-starvation}, (5)~\texttt{no-curriculum},
(6)~\texttt{random-shaping}, (7)~\texttt{no-js},
(8)~\texttt{no-eps-greedy}, (9)~\texttt{full},
(10)~\texttt{no-selector}, (11)~\texttt{identical-shaping},
(12)~\texttt{no-deviation}.}
\label{fig:head_usage}
\end{figure}

\Cref{fig:head_usage} provides two complementary views of the
compositional structure across the ablation suite: per-condition
strategy proportions (left) and a scatter of max-head share against
effective number of active heads, colored by win rate (right).

\section{Architectural Snapshots and Collapse Taxonomy}
\label{app:dev_snapshots}

\Cref{tab:arch_variants} summarizes single-seed architectural variants
explored during development. The GRU $+$ flatten configuration is the
base used for the multi-seed ablation suite. Two further variants
(GRU $+$ mean pool, MHSA $+$ mean pool) collapsed during joint
training and are summarized below.

\begin{table}[h]
\caption{Development architectural snapshots (single-seed, $d=256$).
GRU + flatten is the base used for the ablation suite. The MHSA variants reach a substantially higher 10v10 transfer/adaptation win rate than the GRU + flatten variant despite a lower training
scenario score, but these exploratory runs do not isolate encoder or critic effects.}
\label{tab:arch_variants}
\centering
\small
\begin{tabular}{l l l c c}
\toprule
Variant & Encoder & Critic & 5v5 WR & 10v10 WR \\
\midrule
V1 & MHSA & Flatten & 30\% & 25\% \\
V2 & MHSA & Flatten & 33\% & 19\% \\
V3 & GRU  & Flatten & 52\% & 11\% \\
\bottomrule
\end{tabular}
\end{table}

\paragraph{Lazy collapse (V2).} In V2, head $S_3$ receives more
than $74\%$ of agent-step assignments by the end of joint training.

\paragraph{Winner collapse (V5: MHSA + mean pool).} In V5, assignments concentrated on a
single head ($> 70\%$ usage) within $1$M joint-training steps.

\paragraph{Stable co-existence (V3).} When each head is bootstrapped
through a semantically distinct warmup with sustained motor
commitment (temporal Chase, proximity-sensitive Guard), all four
heads maintain non-trivial usage: \FocusFire $28\%$, \Chase $26\%$,
\Guard $26\%$, \Kite $20\%$. These development runs differed in several design choices, so they cannot isolate the contribution of curriculum separation to the observed usage patterns.

\paragraph{Observed instability under high-epoch PPO.} Attempts to
train \TERIM{} under the high-epoch PPO regime used by the
published MAPPO reference were unstable in our implementation: the
policy diverged within $\sim 250$K joint-training steps with
selector logits drifting toward near-uniform usage and several
specialist heads eventually producing NaN gradients in the actor
softmax. This is reported only as an implementation observation;
a complete analysis would require KL divergence, selector entropy,
gradient norm, and head-usage trajectories across multiple seeds.

\section{LLM-Mediated Audit Pipeline}
\label{app:llm}

This appendix documents the prompt design and pipeline used in the
illustrative LLM-mediated trace analysis of \cref{sec:llm-audit}.

\paragraph{Pipeline overview.} A trace generator
(\texttt{audit\_trace.py}) loads the curated $d=256$ \TERIM{}
checkpoint, runs $N$ test-mode episodes on
\texttt{protoss\_5\_vs\_5} with seeds disjoint from training, and
records a per-step JSON trace. A second script
(\texttt{llm\_audit.py}) submits each episode trace to a
frontier-class language model (here Anthropic's
\texttt{claude-opus-4-5}) with a fixed system prompt and a
templated user message, saving each response with token-usage
metadata.

\paragraph{Per-step trace schema.} Each timestep entry contains:
the timestep index $t$; the team primitive name; the per-agent
primitive assignments; per-agent deviation flags; the chosen action
per agent (mapped to a human-readable label); per-agent absolute
and percentage health; per-agent two-dimensional positions; the
count of agents and enemies still alive; the total enemy health
remaining; and the minimum Euclidean distance from any agent to any
live enemy.

\paragraph{System prompt.} The system prompt is reproduced verbatim
below.

\begin{quote}\small\ttfamily
You are a tactical analyst examining the audit trace of a
multi-agent reinforcement learning policy in StarCraft II
Multi-Agent Challenge v2 (SMACv2), Protoss 5 versus 5.\\[0.4em]
The policy is a hierarchical multi-head architecture (TERIM). At
each timestep:\\
. A team selector chooses one of four named strategies:
FocusFire, Kite, Chase, Guard.\\
. Each of the five agents either follows the team strategy or
deviates to one of the other three.\\[0.4em]
The four strategies have explicit semantics from training-time
reward shaping:\\
. FocusFire: coordinate fire on a single target (high
same-target percentage).\\
. Kite: damage at range, maintain distance from nearest enemy.\\
. Chase: pursue and reduce distance to nearest enemy.\\
. Guard: stay near the lowest-HP ally; defensive posture.\\[0.4em]
The trace records, per timestep, the team strategy, each agent's
strategy, deviation flags, the actions taken, agent HP
percentages, agent positions, enemy counts, and minimum distance
to any enemy.\\[0.4em]
Your job: identify whether the audit trail reveals tactically
meaningful patterns. Specifically:\\[0.4em]
1. Team strategy transitions. When the team selector switches
strategy, can the switch be plausibly explained by tactical
conditions visible in the trace (HP drops, enemy proximity, ally
deaths)? Or does it look unmotivated?\\[0.4em]
2. Per-agent deviations. When an individual agent deviates from
the team strategy, is the deviation tactically sensible (for
example, a wounded agent switches to Guard while the team is in
Chase)? Or does it look noisy?\\[0.4em]
3. Failure mode (lost episodes only). If the episode was lost,
can the failure be diagnosed from the trace?\\[0.4em]
4. No-pattern verdict. If the trace shows no meaningful structure,
transitions are random, deviations are uncorrelated with state, say
so explicitly. Do not invent patterns.\\[0.4em]
Be specific: cite timesteps and agent indices. Quote exact values
from the trace where they support your claim. Keep the analysis to
roughly 200 to 400 words.
\end{quote}

\paragraph{Decoding parameters and cost.} We use
\texttt{claude-opus-4-5} with \texttt{max\_tokens} $= 1500$ and
other generation parameters at their API defaults. A single API
exchange is performed per episode; we do not perform multi-turn
follow-up. Per-episode input length ranged from 19{,}420 to 31{,}844
tokens, output completions from 676 to 849 tokens, wall-clock
latency from 18 to 58 seconds. The full ten-episode pass uses on
the order of 250{,}000 input tokens and 7{,}500 output tokens, at
total cost on the order of single-digit US dollars at current
rates.

\end{document}